\documentclass[sigconf,nonacm]{acmart}
\usepackage[utf8]{inputenc}
\usepackage{tabularx}
\usepackage{enumitem}
\usepackage{CJKutf8}

\AtBeginDocument{%
  }
\usepackage{dblfloatfix} % 让双栏 table* 和 figure* 支持 [b] 置底

\setcopyright{acmlicensed}
\copyrightyear{2018}
\acmYear{2018}
\acmDOI{XXXXXXX.XXXXXXX}
\acmConference[Conference acronym 'XX]{Make sure to enter the correct
  conference title from your rights confirmation email}{June 03--05,
  2018}{Woodstock, NY}
\acmISBN{978-1-4503-XXXX-X/2018/06}

\begin{document}

\title{CultureLens: Steerable Human-AI Video Storytelling with Cultural Transcreation Strategies}

\author{Xiangze Meng}
\email{xmeng560@connect.hkust-gz.edu.cn}
\affiliation{%
  \department{Computational Media and Arts}
  \institution{The Hong Kong University of Science and Technology (Guangzhou)}
  \city{Guangzhou}
  \country{China}
}

\author{Hua Xuan Qin}
\email{hxqin682@connect.hkust-gz.edu.cn}
\affiliation{%
  % \department{Computational Media and Arts} % 如需补充院系可取消此行注释
  \institution{The Hong Kong University of Science and Technology (Guangzhou)}
  \city{Guangzhou}
  \country{China}
}

\author{Rui Yu}
\email{ryu989@connect.hkust-gz.edu.cn}
\affiliation{%
  \department{Computational Media and Arts}
  \institution{The Hong Kong University of Science and Technology (Guangzhou)}
  \city{Guangzhou}
  \country{China}
}

\author{Xinyue Wang}
\email{xwang361@connect.hkust-gz.edu.cn}
\affiliation{%
  % \department{Computational Media and Arts} % 如需补充院系可取消此行注释
  \institution{The Hong Kong University of Science and Technology (Guangzhou)}
  \city{Guangzhou}
  \country{China}
}

\author{Anyi Rao}
\email{anyirao@ust.hk}
\affiliation{%
  \department{Arts and Machine Creativity}
  \institution{The Hong Kong University of Science and Technology}
  \city{Hong Kong}
  \country{China}
}

\author{Pan Hui}
\email{panhui@ust.hk}
\affiliation{%
  \department{Computational Media and Arts}
  \institution{The Hong Kong University of Science and Technology}
  \city{Hong Kong}
  \country{China}
}

\renewcommand{\shortauthors}{Meng et al.}

\renewcommand{\shortauthors}{Meng et al.}

\begin{abstract}
  Short-form videos are essential for cross-cultural communication, yet general-purpose text-to-video AI tools can produce stereotypes or literal translations of cultural terms. However, little research has tackled this. Based on a formative study (N=8), we designed and implemented CultureLens, an interactive video generation workbench that supports creators in explicitly steering cross-cultural translation through four transcreation (translation and creation) modes—Literal, Analogy, Explanation, and Sensation- covering video narrative structure reconstruction, audiovisual presentation, and voice-over narration. Mixed-methods studies from creator (N=18) and audience (N=54) perspectives suggest that CultureLens reduces mental demand compared to a general-purpose LLM baseline while ensuring usability and videos generated reduce stereotypical perception among Western audience. Findings further suggest translation is not merely textual substitution but a restructuring of the video's narrative framework. Moreover, the greater the cultural distance, the more translation choices affect audience comprehension. We discuss design implications for cross-cultural AI creative tools.
\end{abstract}



\begin{teaserfigure}
  \centering
  \includegraphics[width=0.8\textwidth]{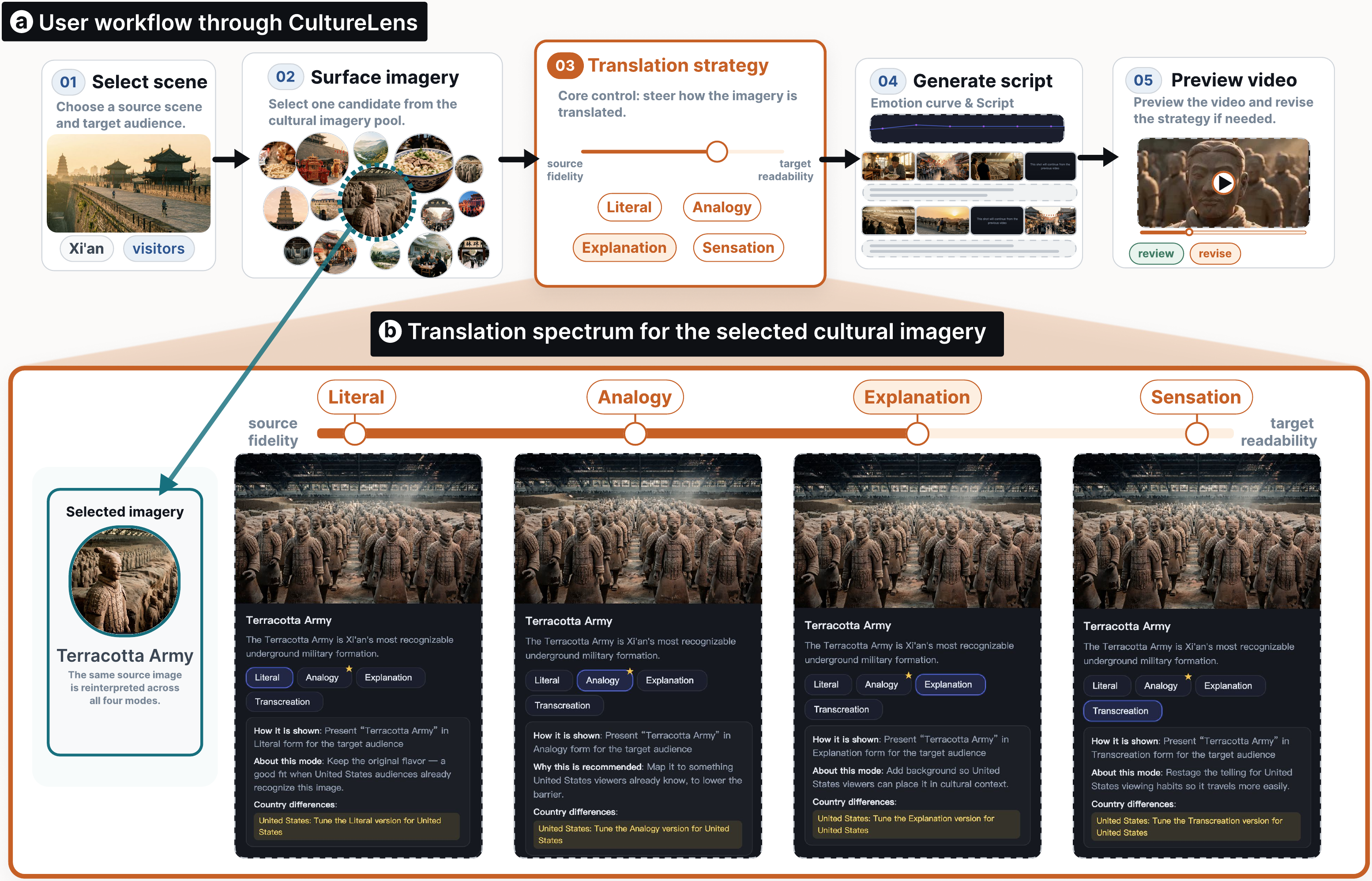}
  \caption{Overview of CultureLens: The system supports an end-to-end authoring workflow (top) where creators select scenes, surface cultural entity, steer transcreation strategies, generate scripts, and preview multimodal video assets. When creators select the ``Terracotta Army'' as the target cultural entity (bottom), they can inspect the concrete translation content and recommendation rationale for each mode (Literal, Analogy, Explanation, and Sensation), and then determine the final transcreation strategy for the video.}
  \Description{The figure shows the CultureLens interface and workflow. The top row illustrates a five-step user workflow: selecting a scene, surfacing cultural entity, choosing a transcreation strategy, generating scripts, and previewing videos. The bottom section presents a translation spectrum for the Terracotta Army, displaying four discrete transcreation cards labeled Literal, Analogy, Explanation, and Sensation with corresponding UI rationale details.}
  \label{fig:teaser}
\end{teaserfigure}

\maketitle

\section{Introduction}

Recent research in generative AI, specifically text-to-video diffusion models, supports its potential in reshaping video content creation by making it more accessible to the general public\cite{qin2024worldsimbenchvideogenerationmodels,he2026videogenerationmodelsworld}. By reducing cross-cultural video creation costs \cite{yao2024humanvsgenerativeai,WAHID20251}, generative AI can be especially relevant to cross-cultural communication and cultural tourism promotion, the information exchange between cultural groups to foster mutual understanding and attract visitors, driving sustainable development, community well-being, and international dialogue\cite{SHIN2026105413,10.1007/978-3-030-94751-4_2,isprs-archives-XLVIII-M-2-2023-1149-2023,FIORUCCI2020102}.

However, cross-cultural content produced by general-purpose generative AI can contain systematic cultural biases. Research suggests that generative AI tend to value convergence, outputting stereotyped symbolic representations of non-Western cultures due to training corpora being dominated by Western data \cite{10.1145/3593013.3594095,Qadri_2023}. For instance, during Chinese cultural content generation, models tend to either reduce Chinese culture to red lanterns, martial arts, or temple monks—top-down, superficial symbols disconnected from real daily Chinese life—or produce literal translations of cultural terms \cite{jaiswal2026t2ibiasbenchmultimetricframeworkauditing,tan2026mitigatingculturalbiasllms}. Creators also lack knowledge of how other cultures' audience might perceive their works \cite{mirowski2026fabulabuildingnarrativestorytelling,Wen_2026,doi:10.1177/01634437241254320}. The lack of understanding in AI tools' underlying mechanisms also force creators to passive compliance, to accept less ideal biased outputs \cite{10.1145/3746027.3755251,https://doi.org/10.1111/asap.70031,CAMPBELL2026}. To regain agency in cultural content decision, creators might need cognitive scaffolding \cite{doi:10.1177/2212585X251400819,Yang2026EnhancingCC,10.1145/3643562.3672611,Hao2026TheMA}.

This problem cannot simply be tackled through improved model capability but requires ensuring creator agency at the interaction level. Existing AI video creation is a highly fragmented process: creators must constantly switch between script generation, machine translation, video generation, and editing software through trial-and-error. This imposes a heavy cognitive load, potentially forcing creators to passively accept less ideal outputs instead of critically examining cultural representation\cite{Al-Tarawneh2024,Katan02072016,bernalmerino2014translation}. Moreover, general-purpose tools equate "cross-cultural" with "translation", literal language conversion. However, cross-cultural communication requires "transcreation"—reorganizing audiovisual expression based on target audience cognitive context while preserving the essence of the source culture. Though existing cross-cultural video content creation tools offer little support for this process at the user interaction level\cite{liang2025univauniversalvideoagent,10.1117/12.3107910,li2026culturesmovemeasuringimproving,BARNES2024101838,11418405}.

Thus, we focus on the following research questions:
\begin{itemize}
\item \textbf{RQ1 (System-Perspective):} How transcreation strategies affect the narrative content and audiovisual structure of cross cultural videos?

\item \textbf{RQ2 (Creator-Perspective):} How does a steerable transcreation workbench influence creators‘ cognitive workload, usability, creative confidence, and sense of cultural agency during cross-cultural video storytelling?

\item \textbf{RQ3 (Audience-Perspective):} How do videos generated under transcreation strategies affect cross-cultural audiences’ comprehension, perceived authenticity, and stereotype perception, and to what extent is this relationship moderated by cultural distance?
\end{itemize}

\textbf{Transcreation} refers to the adaptation of cultural content by preserving the essence of the source culture while reorganizing its audiovisual expression for target audiences. In this work, a \textbf{transcreation strategy matrix} operationalizes this concept as a set of discrete, creator-selectable strategies for adapting individual cultural items, drawing on established typologies of cultural transfer in translation studies\cite{book1,pedersen2007how,Wang2020,4c7680162c084cfe9ed96fa048c723a3}. \textbf{Cross-cultural comprehension} is measured through a combination of objective fact-based questions and subjective understanding ratings, following established approaches in intercultural communication research; \textbf{perceived authenticity} captures whether viewers perceive the cultural content as genuine and concrete rather than artificial or staged, drawing on authenticity frameworks in tourism and media studies.

To answer these questions, we designed, developed, and evaluated CultureLens, a video generation workbench that enables creators to explicitly control cross-cultural transcreation strategies. Specifically, first, we conducted a formative study with eight cross-cultural video professionals to understand existing workflows and identify the core challenges creators face when adapting cultural content for international audiences. Based on these findings, we designed and implemented CultureLens—a system that provides four explicit transcreation modes and embeds them into a complete video generation workflow from conceptualization to final video synthesis. We then evaluated the system from both creator and audience perspectives through a mixed-methods within-subjects study with 18 video creators and a single-blind evaluation with 54 international viewers (27 from the U.S., 27 from South Korea).

Key findings suggest that structured scaffolding can reduce creators' mental demand (by 37.5\%, $p < 0.001$) and allow them to override inappropriate generated cultural analogies. Transcreation effectiveness also depended on cultural distance: adaptive strategies mitigated stereotypical perceptions among Western audiences (2.11/7, $p < 0.05$), yet culturally proximate Korean viewers resisted over-domesticated framing that trivialized shared historical depth. Finally, we identified an audio-visual misalignment, where creators disproportionately fixated on visual polish while audience trust and authenticity were far more fragile to robotic voice-over narration.

This paper offers three primary contributions to Human-Computer Interaction: first, an empirical characterization of breakdowns and agency tensions in cross-cultural generative workflows; second, CultureLens, establishing a reusable interaction paradigm that operationalizes translation theories into steerable, entity-level multimodal generation constraints; and third, generalizable design implications regarding cultural distance and cross-modal trust calibration for future creativity support tools in culturally sensitive domains.

\section{Related Work}
\subsection{Human-AI Co-Creation and Authoring Tools for Video Generation}

Research has explored how LLMs and text-to-video diffusion models can be integrated into video creation tools, mainly focusing on how LLMs can assist narrative ideation, scriptwriting, and material organization and on how diffusion models can enable on-demand visual content generation\cite{yeh2026vidmentocreatingvideostories,wang2024reelframerhumanaicocreationnewstovideo,zheng2025videogenofthoughtstepbystepgeneratingmultishot,10.1145/3491102.3501819}. However, most focus on technical fidelity and sensory aesthetics—such as camera motion smoothness and prompt engineering efficiency\cite{shi2026sentencedramapersonalizedshortform,chen2026promptrelayinferencetimetemporal,ding2025promptdrivenagenticvideoediting,zheng2025videogenofthoughtstepbystepgeneratingmultishot}. These systems treat user input as neutral semantic descriptions by default, lacking the ability to support the deconstruction and adjustment of deep cultural context, narrative perspective, or cultural symbolic meaning.

However, the translation from text to video presents greater challenges in multimodal alignment and spatiotemporal constraints. Traditional transcript-based video editing systems reduce the complexity of nonlinear timeline operations in professional editing software by aligning narrated speech with video footage segments\cite{wang2026rewritingvideotextdrivenreauthoring,flynn2026edityourselfaudiodrivengenerationmanipulation}. Yet creators face difficulties when captured footage is insufficient. To address this, HCI research has increasingly turned to leveraging generative AI for "cross-modal narrative infilling" and "visual reconstruction." For instance, Wang et al.'s ReelFramer explores the cross-modal transformation of long-form news articles into short-form social media videos, using LLMs to distill unstructured news into multi-framework narrative scripts while jointly generating corresponding multimodal visual prompts and storyboards\cite{wang2024reelframerhumanaicocreationnewstovideo}. Yeh et al.'s Vidmento introduces a context-aware generation mechanism that automatically identifies narrative gaps during video production and synthesizes B-roll footage and transition shots tailored to the narrative context\cite{yeh2026vidmentocreatingvideostories}. Xia et al.'s Crosscast parses semantic entities from long-form audio podcasts to automatically retrieve and synthesize complementary audiovisual backgrounds\cite{10.1145/3379337.3415882}. For the challenge of comparing multiple candidate outputs, Huh et al.'s VideoDiff and similar interactive comparison tools support creators in efficiently examining visual differences and stylistic deviations across multiple generation results through side-by-side visualization and feature highlighting\cite{10.1145/3706598.3713417}.

While text-to-video diffusion models such as Sora, Gen-3, and Seedance have achieved significant advances in per-shot fidelity, lighting quality, and dynamic physical simulation\cite{seedance2026seedance20advancingvideo}, their core focus remains on ``making videos more coherent and visually polished'' rather than ``ensuring cultural content is accurately understood by target audiences.'' Creators can drag and trim clips on a timeline and adjust camera movements, yet they cannot specify ``how this cultural element should be presented for a particular target market.'' CultureLens distinguishes itself by advancing video generation from ``controlling visual parameters'' to ``steering narrative framework and cultural context,'' and by deconstructing cultural imagery into discretely composable interactive cards\cite{li2026culturesmovemeasuringimproving,10.1145/3746027.3755251}.

\subsection{Cultural Bias in Generative AI}

As generative AI becomes increasingly prevalent across various domains, the issue of cultural bias in algorithmic outputs has drawn growing attention\cite{FRIEDMAN2026100386}. LLMs and multimodal diffusion models tend to homogenize cultural content, reducing non-Western cultures into stereotypical symbols\cite{bayramli2025diffusionmodelsgloballens}, by producing hollow, top-down promotional perspectives \cite{SREEJESH2026104660,55b1c9f79cb54efaaab2649ba30fda4a}. Such algorithmic biases not only fail to convey the deep structures of high-context cultures but actively reinforce existing stereotypical frameworks among cross-cultural audiences\cite{XAVIER2025100623,FRIEDMAN2026100386}.

However, most existing HCI and FAccT (Fairness, Accountability, and Transparency) research focus on post-hoc auditing and bias detection of model outputs\cite{Rafner2025AgencyIH,Druga_2025,10.1145/3811427.3811443,HABIB2026102234}. While researchers have successfully identified and categorized the types and distributions of cultural biases, they have rarely explored how interaction design empower human creators to actively 'correct' biases during the generative process itself\cite{desimone2024diffusionworldviewerexposingbroadeningworldview,Abishek_2025}. Existing research has largely focused on detecting cultural biases rather than enabling creators to correct them during generation\cite{wei2026transfer,ABDULMAJID2026102781,Michelessa_2025,Eschner_2025}. CultureLens addresses this gap by shifting cultural representation from a model-alignment problem to an interaction design problem. CultureLens addresses this gap: rather than attempting to eliminate bias through model fine-tuning—which has proven extremely difficult in large-scale pretrained models—it leverages interface design to position creators as "cultural gatekeepers," granting them substantive agency to reject inappropriate AI suggestions and actively select cultural translation strategies throughout the video generation workflow.

\subsection{Cross-Cultural Communication, Transcreation, and Cultural Distance}
Cross-cultural communication research provides a theoretical foundation for understanding how cultural content is received across different audiences. Hall's high-context vs. low-context theory posits that high-context cultures, such as China, rely heavily on implicit meaning and shared historical background, whereas low-context cultures, such as those in Europe and America, prefer explicit, direct information encoding\cite{doi:10.1177/1470595811398797}. When high-context content is transmitted to low-context audiences without appropriate transcreation, deep cultural meaning is easily lost---this is the root of cultural discoun\cite{MultilevelCulturalDiscountinAIDrivenCrossCulturalCommunicationEffectivenessofChinaDailysVirtualAnchorYuanxi}. To bridge this gap, translation studies offer the foreignization and domestication framework as a strategic spectrum: domestication assimilates source culture into the target culture's expressive norms, while foreignization deliberately preserves cultural differences\cite{shenkar2001cultural}. The tension between these two approaches corresponds to the dilemma in cross-cultural video creation, between preserving cultural authenticity and ensuring audience comprehension \cite{massidda2022diaz}. Building on this, the concept of transcreation supports that cross-cultural communication is not literal translation but a creative cultural reconstruction of content while preserving the intent, style, and emotional core of the source information\cite{kostopoulou2024new}.

Cultural distance provides an empirical explanation for the differentiated effects of transcreation strategies---the greater the cultural distance, the more easily literal translation strategies fail, and the more significant the audience's comprehension barriers become. Conversely, in contexts with closer cultural distance where East Asian cultural motifs are shared (e.g., between China and South Korea), over-domesticated analogies risk being perceived by audiences as a vulgar trivialization of historical depth, thereby triggering rejection\cite{f5bcfb710b7f42d48145521a1b3bed2e,villacueva2025cammtbenchmarkingculturallyaware}. Although the theories above provide ample explanation for why transcreation is necessary, they have rarely been operationalized as interactive design parameters in computational systems. Existing cross-cultural tools remain at the level of text-based machine translation, failing to address the cultural discount issue in multimodal audiovisual storytelling\cite{Alquran2025}.. CultureLens addresses this gap by operationalizing the transcreation spectrum as a single fidelity--legibility lean together with four discrete, creator-selected strategies, so that those choices can be made per cultural item and then written into generative video production (Section~\ref{sec:system}).

\section{Formative Study}
To explore the design space of integrating cross-cultural transcreation theory with generative video models, we conducted a series of semi-structured interviews to investigate: (1) creators' existing workflows—how they curate symbols, construct narratives, and assess audience suitability; (2) their cultural transcreation strategies—how they adjust narrative perspective, visual pacing, and expression to lower comprehension barriers while preserving source culture. We also examined opportunities and challenges of integrating generative AI into such workflows. Given the diversity of creators' backgrounds, target audiences, and media genres, our goal was to surface the heterogeneity of existing practices and to identify where generative AI could meaningfully extend cross-cultural storytelling.

\subsection{Participants}

We interviewed eight cross-cultural communication professionals (F1–F8) recruited through professional networks and snowball sampling: two communication scholars, two film and media production professionals, two tourism and marketing practitioners, one computational sociologist, and one HCI researcher (Table 1). Six participants had hands-on experience with generative AI tools (e.g., Sora, Runway, Midjourney, DeepSeek) in their daily workflows; two had no in-depth AI production experience but had long been engaged in international communication review and audience research, providing a broader perspective.

\begin{table*}[htbp]
  \caption{Demographics and domain expertise of formative study participants ($N=8$).}
  \label{tab:formative-participants}
  \Description{A table with five columns: ID, Role, Domain Experience, GenAI Experience, and Core Topics. It summarizes the professional backgrounds of eight formative study participants, ranging from communication professors to grassroots video creators, with varying levels of domain and generative AI experience.}
  \centering
  \small
  \begin{tabularx}{\textwidth}{l p{4.2cm} p{3.2cm} p{2.2cm} X}
    \toprule
    \textbf{ID} & \textbf{Role} & \textbf{Domain Exp.} & \textbf{GenAI Exp.} & \textbf{Core Topics / Focus} \\
    \midrule
    F1 & Professor of Communication & Pro (20+ yrs) & Yes (1.5 yrs) & Algorithmic bias, cross-cultural LLMs \\
    F2 & Film Director \& Professor & Pro (15 yrs) & Yes (1 yr) & Audiovisual packaging, framing \& pacing \\
    F3 & Sociology Researcher & Pro (10 yrs) & No & Cultural distance, bottom-up narratives \\
    F4 & HCI Researcher & Intermediate (6 yrs) & Yes (1.5 yrs) & Human-AI co-creation, task scaffolding \\
    F5 & Tourism Marketing Lead & Pro (12 yrs) & Yes (1 yr) & Inbound tourism, de-stereotyping \\
    F6 & Broadcast Content Reviewer & Intermediate (8 yrs) & No & Cultural authenticity, media compliance \\
    F7 & Grassroots Video Creator & Novice (4 yrs) & Yes (1 yr) & Short-form video, prompt trial-and-error \\
    F8 & Visual Production Director & Pro (14 yrs) & Yes (1 yr) & Cultural IP transcreation, gatekeeping \\
    \bottomrule
  \end{tabularx}
\end{table*}

\subsection{Protocol}

Each semi-structured interview lasted about 45-60 minutes. Participants first shared representative cross-cultural or cultural tourism projects, specifically on their cultural framing, narrative structure, and workflows. Those with AI tool experience reflected on how generative AI had empowered or hindered their cultural expression; those without such experience discussed expectations and concerns they have for an ideal tool. All interviews were audio-recorded, transcribed, and analyzed through an inductive coding process, where two HCI researchers iterated between independently coding and meeting to reach an agreement. Participants were offered an equivalent of 20USD in compensation.

\subsection{Findings}\label{f}

Our findings revealed three themes in creators' existing practices and the challenges they face when adapting cultural content for international audiences.

\subsubsection{Existing Cross-Cultural Video Production Workflows}

In traditional workflows that do not rely on specialized AI systems, all creators begin by selecting and refining cultural imagery from the destination, often anchoring on tangible carriers such as historical architecture, intangible cultural heritage, or local cuisine (n=7). F8 described how they revitalize traditional culture through audiovisual language, ``Beauty is universal—we do not compromise the core of the culture, but instead seek perspectives that resonate emotionally with audiences from different nationalities.'' F5 emphasized a broader shift in international promotion from symbol-stacking to authentic lived experience, ``international travelers want to see `Real China'—content that depicts authentic everyday life and ordinary people is far more compelling than grand, top-down narratives.'' To connect fragmented imagery into a coherent narrative, creators typically undertake extensive background research and multiple rounds of script refinement in pre-production and repeatedly adjust cinematography and rhythm in multi-track timeline editors (F2).

\textbf{Core Pain Points in Traditional Cross-Cultural Workflows}. Six participants mentioned difficulty in balancing ``cultural authenticity'' with ``audience accessibility'' when addressing culturally distant audiences, resulting in significant comprehension gaps. F6 candidly observed: ``The content we produce appears beautifully crafted to us, but international audiences often feel it is completely incomprehensible. This often leads us to a lack of confidence in the videos we create.'' Five participants (n=5) pointed out that their localization efforts frequently devolve into mere subtitle translation, lacking deeper cultural transcreation mechanisms, which leads to substantial rework costs downstream. As F1 put it: ``The greatest cost of cross-cultural content is not the production itself, but discovering after the fact that foreign audiences either cannot understand or have misinterpreted it, necessitating a complete redo.'' Moreover, limited production budgets and logistical barriers of international filming limit the range of cultural narratives that small-to-medium-sized creative teams can explore (n=4).

\subsubsection{Opportunities for Augmenting Cross-Cultural Video Creation with Generative AI}

Participants generally viewed generative AI as a key mediator for overcoming the bottlenecks of traditional cross-cultural creation, identifying three core opportunities:

\textbf{O1: Deconstructing implicit cultural context into explicit decision cards.} Creators suggested (n=5) that the most cognitively demanding aspect is not footage editing, but early-stage cultural symbol curation and audience perception assessment. F1 articulated the value of a card-based interface: ``Deconstructing cultural imagery into cards turns `implicit communication risks' into `explicit decision points'—allowing creators to identify, before production begins, which symbols are unintelligible to foreign audiences and which require explanation. This can also greatly enhance the creators' confidence when they are producing videos.'' F5 similarly noted that if a tool could pre-categorize candidate imagery with target-market-specific weights, the cost of early-stage cross-cultural communication would be substantially reduced.

\textbf{O2: Steering tiered transcreation across an explainable spectrum.} Six participants expected AI to move beyond literal machine translation and provide flexible control over how much cultural content is adapted—from preserving the original wording with minimal change to fully restructuring the narrative for the target audience. F1 noted: ``We can start from the most direct literal translation then gradually add layers of explainability as needed—the key is having the flexibility to adjust along the way.'' F2 emphasized the importance of audiovisual multimodality: ``When a cultural symbol appears on screen, it requires not only voice-over narration but also a corresponding adaptation of the cinematic language. If AI could coordinate all of this, efficiency would multiply.''

\textbf{O3: Rapidly generating multiple narrative drafts to support creative iteration.} Five participants noted that the repeated revision of scripts and storyboards before narrative direction decision is time-consuming. F4 observed: ``We often spend a lot of time debating whether certain cultural content can be understood by foreigners but lack the means to validate it.'' F8 added that, if they could quickly generate several script drafts with different emphases, he could make decisions directly based on the texts.

\subsubsection{Core Challenges in Generative AI Cross-Cultural Video Creation}
Despite the promising opportunities, participants also identified critical cultural challenges introduced by existing generative tools in cross-cultural contexts.

\textbf{C1: Cultural flattening induced by algorithmic bias.} Seven participants voiced concerns about stereotypical biases in generative models. F1 noted that LLMs ``readily amplify biases'' and ``reduce complex cultures to stereotypical symbols.'' F8 criticized the model's cultural bias. For instance, when F8 tried to generate an image of a modern Chinese family dinner, the AI kept producing scenes from the Ming and Qing dynasties.

\textbf{C2: The dilemma of translation scale between literal alienation and over-domestication.} Six participants discussed the complexity of calibrating transcreation intensity. Decontextualized literal translation renders content incomprehensible to international audiences; conversely, excessive audience accommodation risks cultural vulgarization. F8 illustrated the bottom line of cultural dignity: analogizing the Terracotta Warriors to ``large-scale figurines'' to appeal to Korean tourists constitutes ``an utterly unacceptable cultural reduction''—figurines are entertainment products, whereas the Terracotta Warriors carry over two millennia of historical depth.

\textbf{C3: Erosion of creator agency and the absence of cultural gatekeeping.} Seven participants opposed entrusting generation to uncontrolled AI models. F8 insisted that when AI conflicts with local cultural understanding, final authority must rest with the creator. F1 stated that AI should be ``an auxiliary tool, not a substitute for our decision-making'', highlighting the need for human review. Two creators (F4, F7) also lamented the inconvenience of switching between multiple platforms, calling for an integrated workspace consolidating imagery curation, transcreation tuning, and storyboard assembly.

\subsection{From Challenges to Design Goals}\label{f:dg}

The three challenges identified in our interviews—stereotypical symbols induced by algorithmic bias (C1), the dilemma of translation scale (C2), and the erosion of creator agency (C3)—converge on a fundamental gap: creators lack an interactive tool that enables them to explicitly steer cultural transcreation strategies throughout the video generation workflow.

\begin{figure*}[htbp]
\centering
\includegraphics[width=\textwidth]{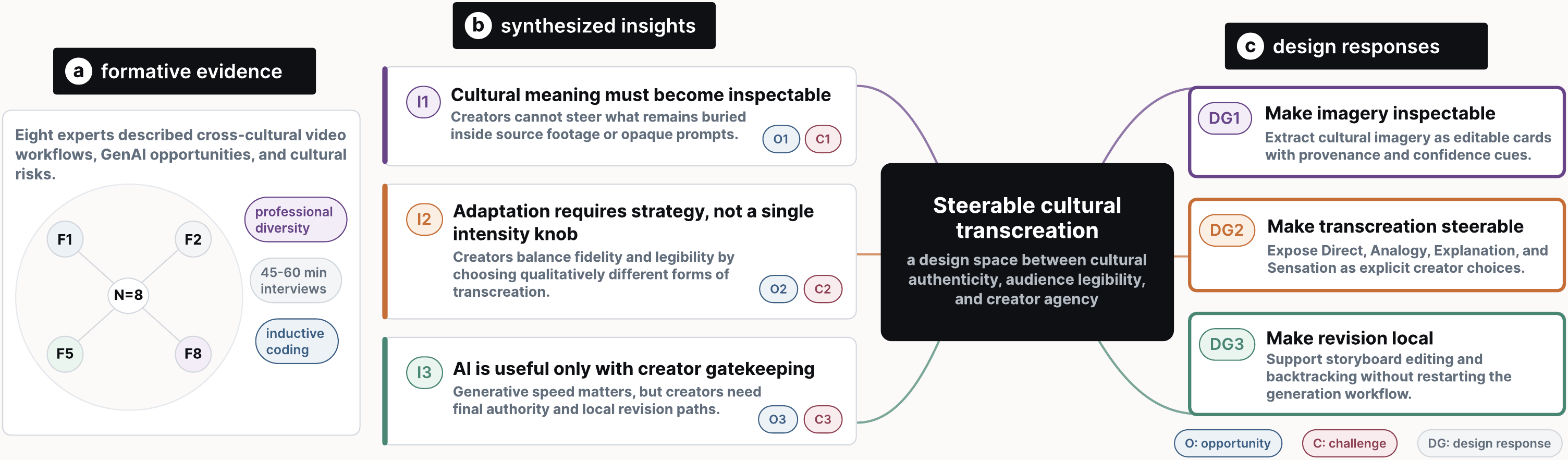}
\caption{\textbf{Formative Study Synthesis Map.} Tracing the design trajectory from (a) formative evidence ($N=8$ expert interviews) to (b) synthesized insights (I1--I3 addressing O1--O3 and C1--C3) centered around steerable transcreation, and translating into (c) concrete system design responses (DG1--DG3).}
\label{fig:formative_study_map}
\end{figure*}

Based on the opportunities (O1–O3) and challenges (C1–C3) identified in our formative study, we synthesized three core insights that inform our overarching design goals (DG1–DG3), grounding them within a steerable cultural transcreation design space (Figure~\ref{fig:formative_study_map}).

As illustrated in Figure~\ref{fig:formative_study_map}, our inductive analysis of the formative interviews ($N=8$) synthesized three critical tensions between creative opportunities (O1--O3) and generative risks (C1--C3): cultural nuances often remain uninspectably buried in opaque prompts (I1), cross-cultural adaptation demands qualitative strategy selection rather than a crude intensity knob (I2), and generative efficiency risks cultural trivialization without human gatekeeping authority (I3). Situated at the intersection of cultural authenticity, audience legibility, and creator agency, these insights delineate a core design space of steerable cultural transcreation. We operationalized this design space into three targeted Design Goals: decomposing implicit meaning into inspectable and editable cultural cards (DG1), providing steerable transcreation modes as explicit authorial choices (DG2), and supporting localized storyboard editing with non-destructive backtracking to prevent disruptive pipeline regenerations (DG3).

DG1 addresses the need to make implicit cultural knowledge visible and inspectable. Creators cannot make informed decisions about what to keep, drop, or adapt if cultural elements remain buried in unstructured source materials. By extracting high-context cultural symbols into structured cards with provenance and confidence scores, the system transforms opaque content into objects that creators can review, edit, and curate before generation begins.

DG2 tackles the central translation dilemma identified in C2—the tension between literal alienation and over-domestication. Rather than forcing creators to choose between two unsatisfactory extremes, the system provides a flexible spectrum of transcreation strategies, from Literal to Sensation, with intermediate options of Analogy and Explanation. Each strategy offers a distinct trade-off between fidelity to the source and accessibility to the target audience, allowing creators to make per-item decisions that reflect both the nature of the cultural element and the expectations of the target audience.

DG3 addresses creators' need for iterative refinement and local control. When a generated shot or script section does not meet expectations, creators need to revise it without restarting the entire workflow. The system supports this through editable storyboards and one-click rollback to previous steps, ensuring that changes propagate forward without discarding prior work.

Together, these three design goals form the foundation of CultureLens. The next section details how they are instantiated in the system's user interface.

\section{The CultureLens System}
\label{sec:system}

Based on the three design goals from Section \ref{f:dg}, we implemented CultureLens, an interactive video generation workbench supporting creation of cultural tourism short videos for international audiences. Its core premise is that cross-cultural video creation is not a problem of language conversion but a sequence of creative decisions on cultural elements to keep, their translation, and their organization into a narrative. CultureLens returns these decisions to the creator and carries them through theme, script, storyboard, voice-over, and the final generated shots.

\subsection{From Expert Practice to a Five-Step Workbench}
\label{sec:system-mapping}

Even without specialized AI tools for cross-cultural video production, the formative study participants followed a recognizable workflow: selecting destination imagery, deciding how to translate those symbols, drafting a narrative, previewing audiovisual outputs, and iteratively refining the piece. CultureLens translates this expert practice into a structured five-step workbench (Figure 3), mapping each interface mechanism directly to our design goals (see Table~\ref{tab:workflow_mapping}).

\begin{table*}[tb]
\centering
\caption{Mapping formative practice and design goals onto CultureLens mechanisms.}
\label{tab:workflow_mapping}
\small
\setlength{\tabcolsep}{4pt}
\begin{tabular}{@{}p{0.13\textwidth} p{0.36\textwidth} p{0.45\textwidth}@{}}
\toprule
\textbf{Step} & \textbf{Expert practice (formative)} & \textbf{CultureLens mechanism} \\
\midrule
\textbf{Step 1: Targeting / Brief} &
Anchor the film in a destination, a market, and a sense of who is watching (F5, F8). &
Source copy/footage input; destination and target market selection; narration language and audience persona tags. \\

\textbf{Step 2: Deconstruct (DG1)} &
Curate tangible carriers---food, architecture, heritage, everyday streets---before writing ($n=7$). &
Category-selected cultural cards with stills, native cultural context, and target-market recommendation ratings. \\

\textbf{Step 3: Transcreate (DG2)} &
Calibrate how much to adapt (F1, F2); refuse analogies that cheapen the source (F8). &
Macro orientation slider; four per-item transcreation modes (Literal, Analogy, Explanation, Sensation) with design rationales. \\

\textbf{Step 4: Storyboard \& Script (DG3)} &
Research, scriptwriting, and multi-track shot planning (F1, F8). &
Thematic backbone candidates; editable bilingual scripts; shot-level storyboard specifying cinematography and narration. \\

\textbf{Step 5: Review \& Synthesis (DG3)} &
Review rendered footage, inspect multimodal coherence, and locally re-edit (F2, F4). &
Shot-by-shot clip preview; video synthesis; and non-destructive backtracking to prior steps without full regeneration. \\
\bottomrule
\end{tabular}
\end{table*}

\paragraph{Card-Based Cultural Deconstruction.}
To address \textbf{DG1}, CultureLens decomposes unstructured destination narratives into discrete visual cards rather than relying on a monolithic prompt. Because cultural misrepresentations, such as of historical eras or motifs, occur at the level of specific cultural carriers, a single global style preset cannot prevent localized errors. Card-based deconstruction allows creators to inspect, curate, and adjust translation strategies on a per-item basis without triggering unintended hallucinations across the rest of the film.

\paragraph{Dual-Layered Transcreation Steering.}
To address \textbf{DG2}, the interface models the tension between cultural fidelity and audience legibility through a two-tiered control mechanism. A macro-level \textit{Orientation Slider} sets the film's overall \textit{skopos}along the foreignization--domestication spectrum, while four discrete per-item modes (\textit{Literal, Analogy, Explanation, Sensation}) provide granular operations for rewriting specific cultural items. Coupling the continuous slider with discrete modes and machine-generated rationales ensures creators can calibrate translation depth to the target audience's cultural distance.

\paragraph{Context-Aware Multimodal Storyboarding.}
To address \textbf{DG3}, the workbench bridges the gap between text-level cultural adaptation and multimodal synthesis while keeping all generation-related decisions fully steerable. Confirmed cards and transcreation modes are directly compiled into a narrative theme, an editable bilingual script, and a shot-level visual storyboard. Each storyboard shot specifies duration, camera motion, shot scale, and synchronized narration, ensuring that abstract cultural adaptations are systematically executed across visual and auditory channels. Crucially, to safeguard creator agency and support cultural gatekeeping, all automated suggestions remain inspectable and overridable: creators can reject inappropriate AI analogies, customize shot prompts directly, or backtrack non-destructively to earlier stages via the persistent navigation bar—selectively regenerating only the affected shots rather than re-rendering the entire video.

\subsection{System Interface and Workflow}
\label{sec:walkthrough}

\begin{figure*}[htbp]
\centering
\includegraphics[width=\textwidth]{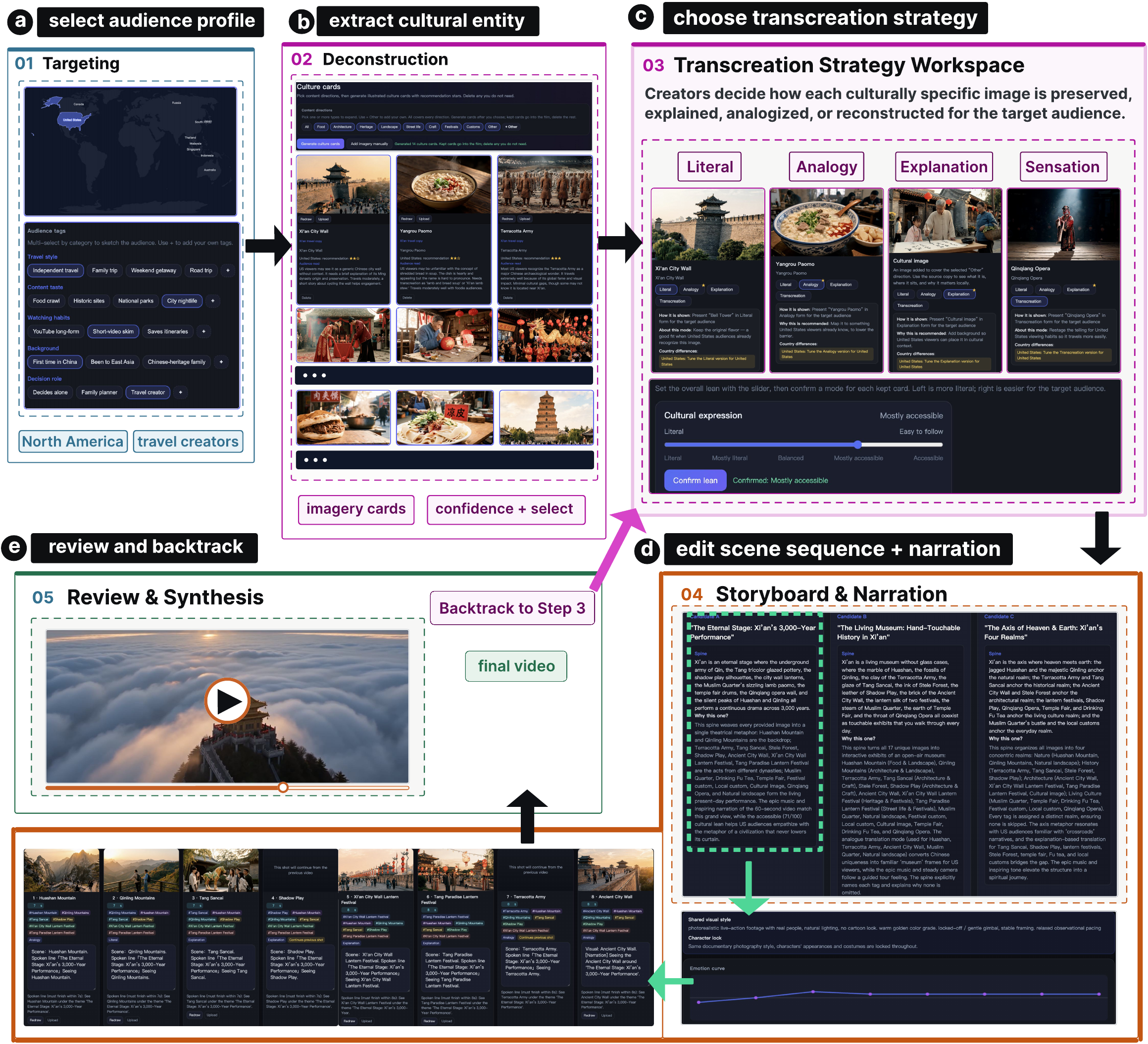}
\caption{The CultureLens system workflow: (a) select the source cultural destination, target region, and configure the audience profile; (b) extract and inspect cultural entities based on system suggestions; (c) choose an entity-level transcreation strategy balancing AI recommendations and creator preferences; (d) generate and edit the multimodal storyboard and narration script; and (e) preview video clips and synthesize the final localized video.}
\label{fig:culturelens_workflow}
\end{figure*}

Below, we walk through each stage from CultureLens System. Figure~\ref{fig:culturelens_workflow} provides an overview of this end-to-end workflow.

% FIGURE: one-row pipeline. Brief → Cards → Slider+four modes → Theme/script/storyboard/clips/merge.

\paragraph{Stage 1: Brief.}
The creator begins by copying and pasting a destination description or uploading existing video clips. Then they pick one or more countries from a world map. They also choose a narration language—like English or Korean depending on the target region, such, as South Korea. This language will be used for the voice-over in subsequent video generation. The creator can select Audience tags, for the travel style, content preference, viewing habits, cultural background, decision-making role, from a list of audience descriptors or add them manually. This stage establishes who the video is for, what language it speaks, and what source material it builds upon.

\paragraph{Stage 2: Deconstruct.}
The creator first selects content directions—cuisine, architecture, heritage, crafts, and so on—then generates a set of cultural cards. Each card represents one cultural entity extracted from the source material: a named dish, a building, a custom. A card includes a still image (generated from a prompt), a local interpretation that explains what the item means in its original context, and a three-level recommendation rating for the selected market, along with a brief summary of potential misunderstandings. The model generates one to three cards per selected category. Creators can delete cards, add new ones manually, or regenerate still images.

\paragraph{Stage 3: Transcreate.}
This stage consists of two coupled layers. The first layer handles cinematic style controls: visual medium, camera movement, narrative pacing, voice-over style, video duration, and so on. These choices are written into subsequent visual and audio generation prompts. The second layer manages cultural translation control. A single slider sets the video's overall orientation—from staying closer to the source material to being easier for the target audience to understand. Once the creator confirms the orientation, the system drafts four candidate ways of presenting each retained card and highlights one recommended mode. Each card shows how all four modes would present the item, along with a brief design rationale and, when multiple countries are selected, per-market difference notes. The star is a suggestion, not a lock—all four modes remain clickable, and creators can adopt the recommended mode or switch to any other.

\paragraph{Stage 4: Storyboard \& Script.}
With cards and modes confirmed, the system proposes theme candidates as narrative backbones. Confirming the theme generates an editable bilingual script and automatically compiles a detailed visual storyboard. Each shot explicitly outlines camera trajectory, shot scale, duration, and synchronized voice-over aligned with its designated transcreation mode. Creators can edit scripts, reorder shots, or adjust camera prompts directly.

\paragraph{Stage 5: Review \& Synthesis.}
Creators can preview video clips shot-by-shot, regenerate individual frames or audio lines if needed, and merge all approved segments into the final localized video. A persistent navigation bar supports non-destructive backtracking. Specifically, creators can return to Step 4 to adjust shot details, Step 3 to reconfigure translation modes, or Step 2 to swap cultural cards, updating only the affected assets rather than re-rendering from scratch.

\subsection{The Four Modes: Definition and Rationale}

For \textbf{DG2}, CultureLens adapts Pedersen's cultural transfer taxonomy~\cite{Pedersen2007HowIC,Pedersen01102016} into four discrete generation operations across the continuum from foreignization to domestication: \textbf{Literal}, \textbf{Analogy}, \textbf{Explanation}, and \textbf{Sensation}. Rather than treating translation as mere text replacement, each mode serves as a structural template that systematically drives both the voice-over script and diffusion-based visual generation:
\begin{itemize}[leftmargin=*]
  \item \textbf{Literal:} Preserves original terminology and phonetic naming with minimal textual modification, driving direct, documentary-style visual framing.
  \item \textbf{Analogy:} Anchors the cultural element to a familiar target-culture referent to establish immediate cognitive accessibility.
  \item \textbf{Explanation:} Unpacks the historical context, craft, or social function of the cultural element semantically, informing narration and macro/close-up visuals.
  \item \textbf{Sensation:} Reframes the scene around universal human sensations, urban rhythms, and atmospheric moods, prioritizing emotional resonance over morphological fidelity.
\end{itemize}

\begin{table*}[htbp]
  \caption{Four transcreation modes: definition and illustration using \textit{hulatang} as an example.}
  \label{tab:four-modes}
  \centering
  \small
  \begin{tabularx}{\textwidth}{l p{3.8cm} X}
    \toprule
    \textbf{Mode} & \textbf{Operation} & \textbf{Example (\textit{hulatang})} \\
    \midrule
    \textbf{Literal} & Keep the source name and visuals. No analogy, no explanation. & Voice-over: ``This is hulatang.'' Picture: a bowl of soup, a street stall. \\
    \addlinespace[0.45em]
    \textbf{Analogy} & Build a cognitive bridge using a referent the audience already knows. & Voice-over: ``It's like a peppery breakfast chowder.'' Picture: the soup remains, with the stall still visible. \\
    \addlinespace[0.45em]
    \textbf{Explanation} & Keep the source name; add function, season, or background in the narration. & Voice-over: ``A dawn-market soup of pepper and beef, eaten to warm workers before stalls open.'' Picture: can show the morning labor the narration refers to. \\
    \addlinespace[0.45em]
    \textbf{Sensation} & Rewrite the experiential offer. The source name may recede. & Voice-over: ``On a cold morning, this bowl is how the city wakes you.'' Picture: close, sensory, non-lecturing. \\
    \bottomrule
  \end{tabularx}
\end{table*}

In the interface, each cultural card displays candidate drafts across all four modes, accompanied by an AI-generated design rationale explaining their communicative trade-offs. While the system highlights a recommended mode aligned with the destination brief and the macro orientation slider, the selection remains fully interactive and modifiable by the creator. Table~\ref{tab:four-modes} illustrates how switching modes directly dictates shot scales, camera trajectories, and bilingual voice-over lines using \textit{hulatang} (a Central Plains peppered stew) as an example.

The four modes are presented in the interface as a row of clickable chips on each card. The system stars one recommended mode based on the global slider position, but all four remain selectable. Creators can adopt the recommendation or switch to any other mode at any time. When a mode is switched, the card area updates the voice-over example and design rationale in real time, allowing creators to see ``what this telling would look like'' before committing to a decision. This design directly operationalizes the gatekeeping authority that F8 insisted on: the system suggests, but the creator decides.

\subsection{From Transcreation to Multimodal Generation}

Selecting a transcreation mode on a cultural card must actually reach the final generated video. Video generation involves multiple decision dimensions: narrative structure, voice-over content, and visuals. Most video generation tools treat these dimensions as independent parameters to be controlled separately. CultureLens takes a different approach: the transcreation mode selected on a card serves as a unified constraint that simultaneously affects all three dimensions. To achieve this, we build a bridge between the chosen mode and the final video output.

\textbf{Narrative structure.} The mode on each card determines how its corresponding cultural element appears in the storyboard. A Literal card may be presented directly without additional setup; an Explanation card needs to be placed at a pace that allows the voice-over to elaborate. Theme and storyboard generation are both constrained by the card modes, ensuring that the narrative rhythm accommodates the informational load each mode requires.

\textbf{Voice-over.} The spoken line must follow the rules corresponding to its mode: Literal keeps the original name—no analogy, no explanation; Analogy must include an explicit "like/as" comparison; Explanation keeps the original name and adds background information; Sensation avoids dictionary-style definitions and pursues experiential expression. These rules are written directly into the prompts that generate the voice-over.

\textbf{Visuals.} Visual generation is also constrained by the mode. Literal visuals retain identifying details of the source scene; Analogy visuals may create visual echoes with the target-culture referent but do not replace the source object; Explanation visuals can show the content referred to in the narration; Sensation visuals emphasize sensory atmosphere without relying too heavily on textual explanation.

\begin{figure*}[htbp]
\centering
\includegraphics[width=\textwidth]{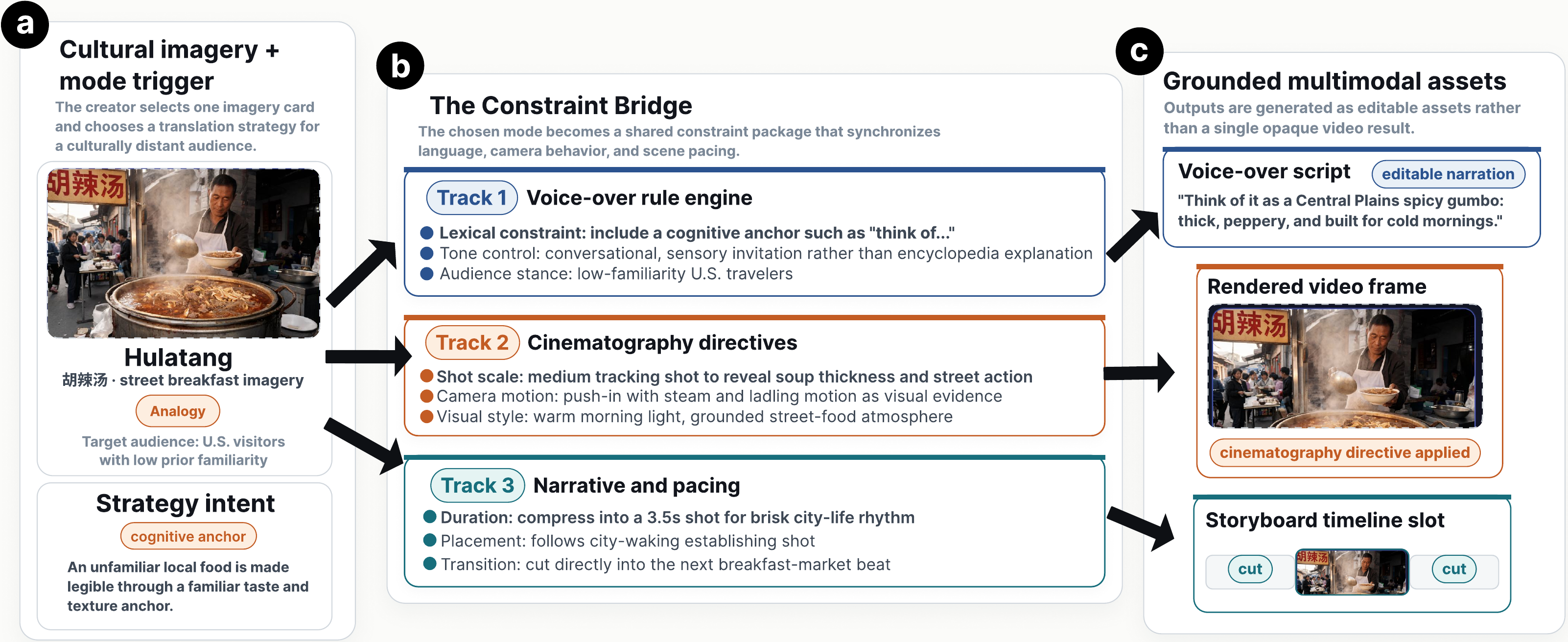}
\caption{The Constraint Bridge Mechanism: Operationalizing a selected transcreation mode into a synchronized tri-track constraint package: (a) entity-level mode selection with communicative intent, (b) compilation across voice-over, cinematography, and pacing rules, and (c) synthesis into modular, inspectable multimodal assets.}
\label{fig:constraint_bridge_mechanism}
\end{figure*}

The three dimensions are coupled through the shared mode constraint, rather than being independent of one another. This means that choosing a transcreation mode does not merely change the wording of the voice-over—it simultaneously adjusts the voice-over content, visual presentation, and narrative structure. Figure~\ref{fig:constraint_bridge_mechanism} illustrates this constraint bridge mechanism: an entity-level mode selection is compiled into synchronized voice-over, cinematography, and pacing rules, and then synthesized into modular, inspectable multimodal assets.

\subsection{Implementation}

CultureLens is a web-based workbench with a FastAPI backend serving a static frontend client. The system orchestrates multiple AI services through a unified gateway: text-based tasks are handled by DeepSeek-V4-Flash on Alibaba Cloud Bailian; card and storyboard stills are generated by Seedream 5.0 on Volcano Engine Ark; per-shot video clips are produced by Seedance 2.0 Mini on Ark, using the corresponding Seedream still as a reference frame.

Three implementation details are worth noting for interpreting our evaluation. First, the four-mode transcreation engine is not a trained cultural translation model—it is a prompt-based rule set combined with a mapping rule that translates the slider position into a recommended-mode band. The system constrains generation through explicit, human-readable instructions rather than learned policies. Second, creator agency is implemented as interface-level authority—deleting cards, switching modes, editing scripts, regenerating shots—rather than an automated downstream reviewer. Third, mode-to-output coupling is achieved through structured prompt composition: when generating a shot, the system writes the mode-specific rule set, the confirmed voice-over, and the corresponding visual instruction into a single prompt. The mode is not a tag for the model to "consider" but a direct constraint embedded in the prompt, ensuring that switching modes simultaneously changes what is said and what is shown.

\section{Evaluation}

We conducted a dual-perspective empirical evaluation. Study 1 examined examined how transcreation strategies reshape the narrative and audiovisual structure of generated videos(RQ1) and how CultureLens affects creators' cognitive load, usability, and agency (RQ2). Study 2 examined whether the system-generated videos improve cross-cultural comprehension and perceived authenticity across different cultural distances (RQ3).

\subsection{Study 1: Creator Evaluation and Video Structural Analysis(RQ1, RQ2)}

\subsubsection{Experimental Design and Conditions}

For the creator perspective study, we used a balanced incomplete block design with a Latin square counterbalancing scheme. Specifically, eighteen participants were divided into three groups of six. To ensure pair-wise comparisons were strictly balanced, we had each participant complete two rounds of video creation using two different tools.

To isolate the specific contribution of the transcreation matrix from the broader authoring pipeline, we established three comparative conditions:

\begin{itemize}
    \item \textbf{Condition A (Baseline - Fragmented Workflow):} Participants used a general-purpose LLM (DeepSeek) for scriptwriting, then manually copied and adapted prompts into Seedance for video generation, replicating prevailing commercial authoring habits.
    \item \textbf{Condition B (CultureLens w/o Transcreation):} An ablated variant providing card deconstruction and multimodal storyboarding, but omitting the transcreation strategy matrix (reverting to default literal translations without adaptive modes or design rationales).
    \item \textbf{Condition C (CultureLens - Full System):} The complete proposed workbench, integrating card deconstruction, the steerable four-mode transcreation matrix (Literal, Analogy, Explanation, Sensation), and contextual design rationales.
\end{itemize}

The three groups compared A vs. B, A vs. C, and B vs. C respectively.

We also aimed to diminish biases related to the destination by choosing Luoyang and Xi'an as destinations. These cities have similar levels of historical depth (both ancient capitals for thirteen dynasties) and of international recognition. Destinations and target markets (U.S. and South Korea) were counterbalanced using a Latin square design.

\subsubsection{Participants}

We recruited video creators through university creative media communities and professional network. A creator was eligible if they had at least 6 months of video creation experience, familiarity with popular editing tools, and no experience creating cross-cultural content for international audiences. Our creator participants (11 females and 7 males; with 13 aged 18–25 and 5 aged 26–35) had educational backgrounds including bachelor's (n=7), master's (n=9), and doctoral (n=2) degrees. Each provided informed consent and received an equivalent of 10USD compensation upon completion.

\subsubsection{Procedure}

Each participant completed two 35-minute video creation rounds (one per condition). In each round, they produced a 45–60 second promotional video for a specified international audience (U.S. or South Korea) using fixed source materials. Between rounds, they took a 5-minute break and completed post-task questionnaires. A 10-minute semi-structured interview followed both rounds. The full session lasted about 90 minutes.

\subsubsection{Measures and Data Analysis}

On the creator side, our measures centered on cognitive load and usability. We captured cognitive load with the Raw NASA-TLX(six dimensions, 7-point Likert) and usability with the SUS. Both instruments are widely validated in HCI and creativity support tool research. For RQ1, we additionally derived objective structural metrics from the 36 generated videos (18 participants $\times$ 2 rounds). These included mean shot duration, narration density (words per second), visual framing distribution (e.g., close-up vs. wide shot ratio), and average on-screen duration of cultural entities. Interaction logs recorded time spent on each stage, card modifications, transcreation mode switches, and script edits. We transcribed the semi-structured interviews and analyzed them thematically. For the quantitative analysis, we compared within-subject conditions using paired t-tests or Wilcoxon signed-rank tests, and between-group conditions using ANOVA, with Cohen's d as the effect size measure. Structural metrics were compared across transcreation modes using ANOVA. Two researchers iterated between independently coding the interview transcripts and meeting to reach consensus.

\subsection{Study 2: Audience Evaluation (RQ3)}

\subsubsection{Participants and Cultural Distance Stratification}

We recruited international viewers through Prolific, whom we split into two groups based on cultural distance: a group of high cultural distance from the United States (n=27) and another of low cultural distance from South Korea (n=27). We screened them based on residence in the target country, the country's native language proficiency, and lack of long-term experience in mainland China. After excluding responses of participants who failed the attention check, we had 54 valid responses (91.5\% validity rate). Participants received monetary compensation equivalent to 1 USD for the 5-minute session.

\subsubsection{Video Stimuli and Assignment}

From the 36 videos produced in Study 1, 18 were selected through stratified random sampling, balanced across destination (9 for each of Luoyang and Xi'an ) and condition (6 for each of A, B, and C). The study used a single-blind between-subjects design. Specifically, each participant watched exactly one video, eliminating contrast effects. Each video was assigned to three target-market participants (18 $\times$ 3 = 54). Videos were presented without condition labels, keeping participants fully blind to the generation tools and hypotheses.

\subsubsection{Measures and Procedure}

Audience-side measures assessed comprehension, perceived authenticity, and stereotype perception—the core constructs in RQ3. The pre-test collected demographics, prior travel to China experience information, and baseline familiarity with the target city. The post-test included an attention check and items measuring cultural understanding, perceived authenticity, stereotype perception, everyday immersion, and audiovisual appeal on 7-point Likert scales. Objective retention was measured separately through three multiple-choice fact questions (0--3). These items were grounded in High/Low-Context Theory, Cultural Discount Theory, Authenticity Theory, Orientalism, and generative AI bias auditing frameworks. An optional open-ended question collected qualitative feedback.

Each participant completed the session in approximately 5 minutes.

\section{Results}

Our results come from two studies. The first focuses on what creators did and what their videos look like, combining objective structural metrics (RQ1) with more subjective NASA-TLX, SUS, and creative confidence measures and the thematic analysis of interviews (RQ2). The second study moves to audiences, asking how comprehension, stereotype perception, authenticity, and cultural distance shape reception (RQ3). A final synthesis puts creator and audience perspectives side by side.

\subsection{Study 1: Creator Evaluation Results(RQ1, RQ2)}
\label{sec:creator_results}

\subsubsection{Objective Structural Results (RQ1)}

Across the 36 generated videos, transcreation modes left clear structural traces. Table~\ref{tab:video_structural} reports the numbers. When \textit{Explanation} was used, shots ran longer (M = 5.18\,s) to give the denser narration (3.41\,words/s) space to unfold. The visual track relied on macro close-ups (68.7\%) to carry historical context. \textit{Sensation} pulled in the other direction—shots shortened to 2.74\,s and narration dropped to 1.65\,words/s. The mode selected on a card thus leaves the card: it shapes how long each shot holds, how much narration runs over it, and how close the camera sits.

\begin{table*}[t]
\centering
\caption{Video structural metrics across transcreation modes (Mean $\pm$ SD).}
\label{tab:video_structural}
\small
\begin{tabular}{lccc}
\toprule
\textbf{Transcreation Mode} & \textbf{Mean Shot Duration (s)} & \textbf{Narration Density (words/s)} & \textbf{Close-Up / Macro Ratio (\%)} \\
\midrule
Literal       & 3.42 $\pm$ 0.41 & 2.18 $\pm$ 0.32 & 28.4\% \\
Analogy       & 3.85 $\pm$ 0.38 & 2.54 $\pm$ 0.29 & 41.2\% \\
Explanation   & 5.18 $\pm$ 0.52 & 3.41 $\pm$ 0.35 & 68.7\% \\
Sensation     & 2.74 $\pm$ 0.36 & 1.65 $\pm$ 0.24 & 54.6\% \\
\midrule
Omnibus Test  & $F(3, 104) = 48.62^{***}$ & $F(3, 104) = 62.14^{***}$ & $F(3, 104) = 31.85^{***}$ \\
\bottomrule
\multicolumn{4}{l}{\footnotesize $^{***}p < 0.001$.}
\end{tabular}
\end{table*}

\subsubsection{Quantitative Results: Usability, Cognitive Load, and Creative Confidence (RQ2)}

Usability followed a clear ordering. Condition C (CultureLens - Full System) came out on top at SUS = 74.58 (SD = 8.20), ahead of Condition A (Baseline: SUS = 65.42, $p = .004$) and well ahead of Condition B (CultureLens w/o Transcreation: SUS = 59.33, $p < .001$). The more interesting number is Condition B, which fell below the Baseline. Giving creators structure without the transcreation matrix seems to produce a ``half-finished'' feel—users can see the risks but have no way to act on them—and that turns out to be worse than having no scaffolding at all. Creators also mentioned that CultureLens had ``well-integrated functions'' (SUS item 5) and was ``easy to learn'' (SUS item 3). Creator-side measures are in Table~\ref{tab:creator_measures}.

Cognitive load told a similar story. Mental demand fell from Baseline ($M=4.67$) to Condition B ($M=2.77$) and Condition C ($M=2.92$). While the full system (Condition C) achieved a 37.5\% reduction ($p<.001$), Condition B showed a slightly larger drop of 40.7\% ($p<.001$), likely because Condition B offered fewer interactive configuration choices (albeit at the severe cost of usability and agency).. What the card-based extraction and transcreation matrix seem to do is turn fuzzy cross-lingual prompt engineering into a series of discrete choices, so creators no longer have to hold several AI platforms in their head at once. Effort dropped from Baseline (M = 4.08) to Condition C (M = 2.67), a 34.6\% reduction ($p = .001$). Frustration was lowest in Condition C (M = 2.50), against Baseline (M = 3.58) and Condition B (M = 3.42)—the partial system, notably, did not bring frustration down. Creative confidence peaked in Condition C (M = 5.24), well above Baseline (M = 3.12) and Condition B (M = 3.68), $p < .001$.

\begin{table*}[htbp]
\centering
\caption{Linear Mixed Model (LMM) results for creator-side measures (Estimated Marginal Means $\pm$ SE, controlled for participant random intercepts).}
\label{tab:creator_measures}
\small
\begin{tabular}{lccccc}
\toprule
\textbf{Metric} & \textbf{Cond A (Base)} & \textbf{Cond B (Abl)} & \textbf{Cond C (Full)} & \textbf{Omnibus $F$-test} & \textbf{Post-Hoc (Tukey-adjusted)} \\
\midrule
SUS Usability (0--100)      & 65.42 $\pm$ 2.25 & 59.33 $\pm$ 2.48 & 74.58 $\pm$ 2.37 & $F(2, 15.8) = 14.82^{***}$ & C > A$^{**}$, C > B$^{***}$ \\
Mental Demand (1--7)        & 4.67 $\pm$ 0.28  & 2.77 $\pm$ 0.24  & 2.92 $\pm$ 0.23  & $F(2, 15.4) = 18.24^{***}$ & C < A$^{***}$, B < A$^{***}$ \\
Effort (1--7)               & 4.08 $\pm$ 0.26  & 3.33 $\pm$ 0.25  & 2.67 $\pm$ 0.22  & $F(2, 16.1) = 10.45^{**}$  & C < A$^{***}$, C < B$^{*}$ \\
Frustration (1--7)          & 3.58 $\pm$ 0.31  & 3.42 $\pm$ 0.31  & 2.50 $\pm$ 0.23  & $F(2, 15.2) = 6.12^{*}$    & C < A$^{**}$, C < B$^{*}$ \\
Creative Confidence (1--7)  & 3.12 $\pm$ 0.25  & 3.68 $\pm$ 0.22  & 5.24 $\pm$ 0.23  & $F(2, 15.9) = 24.36^{***}$ & C > A$^{***}$, C > B$^{***}$ \\
\bottomrule
\multicolumn{6}{l}{\footnotesize Denominator degrees of freedom calculated via Satterthwaite's approximation. $^{*}p < 0.05$, $^{**}p < 0.01$, $^{***}p < 0.001$.}
\end{tabular}
\end{table*}

\subsubsection{Qualitative Results: Creator Agency and Gatekeeping Behaviors (RQ2)}

We analyzed semi-structured interview transcripts using thematic analysis. Two researchers iterated between independently coding the transcripts and meeting to reach consensus. Two core themes emerged regarding how creators engaged with CultureLens.

\textbf{Theme 1: Creators preferred explicit structured scaffolding over black-box prompting.} Most creators (n=15) said that in the Baseline condition, the blank text box often left them unsure of ``how to instruct the AI to translate properly.'' CultureLens's cards turned that ambiguity into discrete decision units. P4 put it this way: ``In previous tools, I had to write dozens of words to describe that `roujiamo is not a hamburger,' yet the system still generated something unrecognizable. The cards laid out the imagery, misinterpretation cues, and transcreation options on the table—I just needed to choose. This greatly reduced my early-stage anxiety.'' P1 had a similar take: ``This platform is specialized—it saved me a lot of thinking; it just generated things directly.''

\textbf{Theme 2: Creators actively overrode and revised—calibrated trust and cultural gatekeeping.} Creators did not simply accept the AI's star-recommended options. They overrode them, often on cultural grounds. Historical monuments and culturally significant artifacts (the Terracotta Warriors, Longmen Grottoes) were a frequent trigger: several creators rejected the AI's over-simplified ``Analogy'' suggestions outright. P7 recalled: ``The AI suggested analogizing the Terracotta Warriors to `ancient collectible action figures' to appeal to American youth culture. I overrode it to `Explanation' mode—these are the Qin Dynasty's imperial guard from over two thousand years ago, with historical solemnity. You can't trivialize cultural dignity just to cater to the audience.'' Another creator (P10) corrected an AI-generated scene of tourists touching artifacts, noting that ``this is strictly prohibited in China.'' Taken together, these behaviors suggest that CultureLens gave creators room to act as cultural gatekeepers—vetoing suggestions that felt wrong and holding the line on cultural dignity.

\subsection{Study 2: Audience Evaluation Results(RQ3)}
\label{sec:audience_results}

\subsubsection{Quantitative Results: Stereotype Mitigation, Comprehension Gain, and the Role of Cultural Distance}

\begin{figure*}[htbp]
  \centering
  \includegraphics[width=\textwidth]{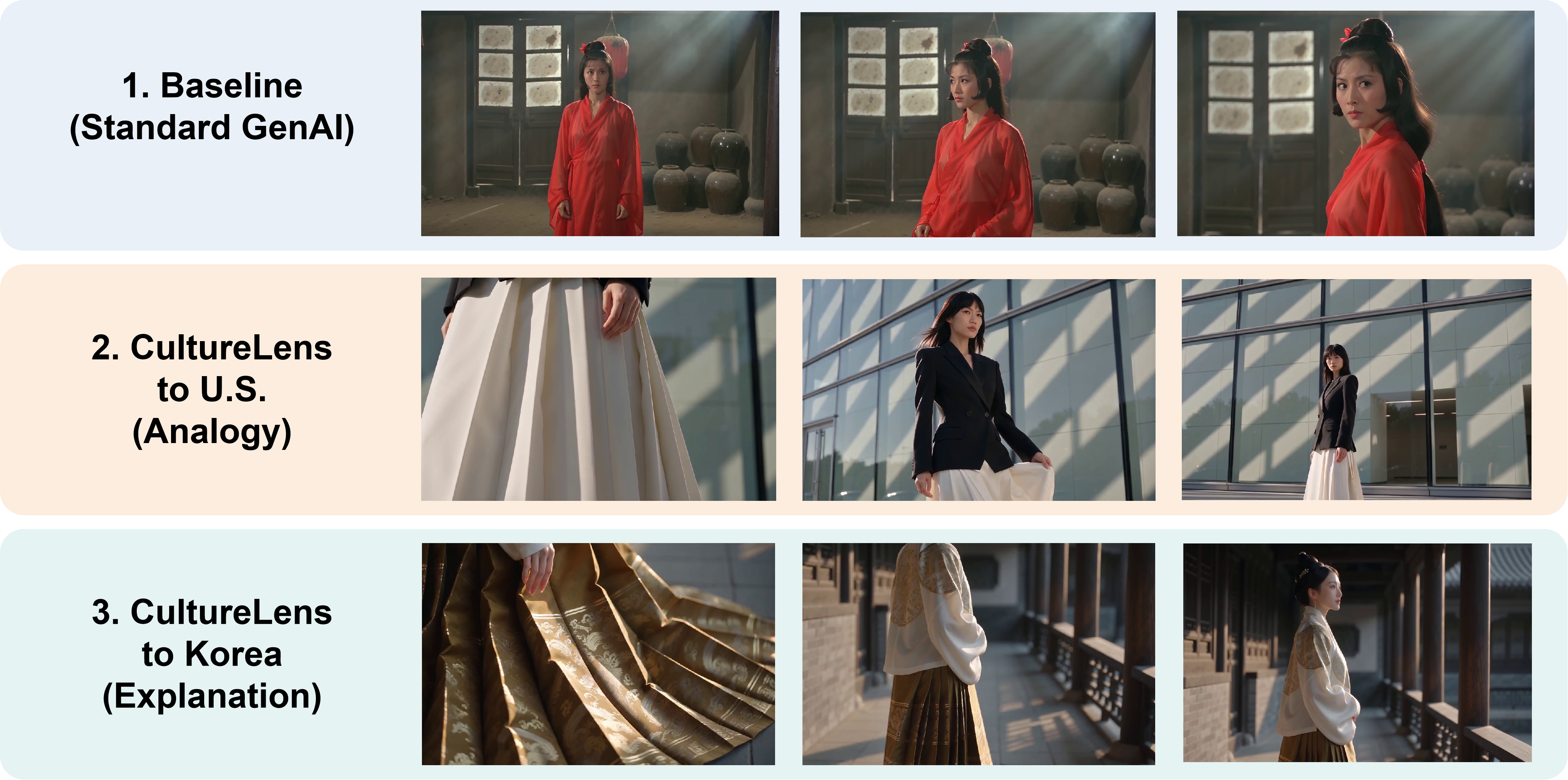}
  \caption{Preview frames of generated videos under identical subject poses across three authoring approaches: (A) Baseline standard GenAI, (B) CultureLens adapted for U.S. viewers via Analogy mode, and (C) CultureLens adapted for South Korean viewers via Explanation mode.}
  \label{fig:different}
\end{figure*}

Questionnaire data of the viewers (N = 54) suggest that effectiveness of cross-cultural video communication depends on the audience's cultural distance. Figure~\ref{fig:different} shows representative preview frames under identical subject poses across the three authoring approaches, illustrating how the visual style shifted with the transcreation strategy. Table~\ref{tab:audience_measures} reports the estimated marginal means across conditions and cohorts.

\begin{table*}[htbp]
\centering
\caption{Audience reception across cultural distance cohorts (HLMM Estimated Marginal Means $\pm$ SE).}
\label{tab:audience_measures}
\small
\begin{tabular}{llcccc}
\toprule
\textbf{Target Cohort} & \textbf{Metric} & \textbf{Cond A (Base)} & \textbf{Cond B (Abl)} & \textbf{Cond C (Full)} & \textbf{Contrasts} \\
\midrule
U.S. Audience          & Stereotype Perception (1--7)   & 2.88 $\pm$ 0.31 & 2.74 $\pm$ 0.28 & 2.11 $\pm$ 0.25 & $C < A^{*}$ ($p = 0.042$) \\
(High Distance)        & Subjective Comprehension (1--7)& 1.88 $\pm$ 0.26 & 2.02 $\pm$ 0.24 & 2.33 $\pm$ 0.22 & $C > A^{*}$ ($p = 0.048$) \\
                       & Objective Retention (0--3)     & 1.11 $\pm$ 0.22 & 1.33 $\pm$ 0.20 & 1.89 $\pm$ 0.19 & $C > A^{*}$ ($p = 0.015$) \\
\midrule
S. Korea Audience      & Stereotype Perception (1--7)   & 2.44 $\pm$ 0.29 & 2.00 $\pm$ 0.25 & 3.38 $\pm$ 0.32 & $C > B^{**}$ ($p = 0.003$) \\
(Low Distance)         & Perceived Authenticity (1--7)  & 3.12 $\pm$ 0.30 & 3.65 $\pm$ 0.28 & 2.45 $\pm$ 0.29 & $C < B^{**}$ ($p = 0.008$) \\
                       & Objective Retention (0--3)     & 2.11 $\pm$ 0.24 & 2.33 $\pm$ 0.21 & 1.78 $\pm$ 0.22 & n.s. ($p = 0.082$) \\
\bottomrule
\multicolumn{6}{l}{\footnotesize Note: Models controlled for Acoustic Naturalness and Baseline Familiarity. $^{*}p < 0.05$, $^{**}p < 0.01$.}
\end{tabular}
\end{table*}

\textbf{U.S. audience (high cultural distance, n=27):} The transcreation matrix showed significant advantages. Orientalist stereotype perception decreased from Baseline (2.88) to CultureLens - Full System (2.11, $p = .042$), cultural comprehension increased from Baseline (1.88) to the full system (2.33, $p = .048$), and objective retention improved from Baseline (1.11) to the full system (1.89, $p = .015$). This suggests that ``Analogy'' and ``Transcreation'' successfully broke through shallow symbols such as red lanterns and kung fu, narrowing the psychological distance. One U.S. participant noted that ``it's like a peppery breakfast chowder'' helped them understand the dish.

\textbf{South Korean audience (low cultural distance, n=27):} An interesting cultural schema reversal emerged. South Korean viewers rated stereotype perception extremely low for the w/o Transcreation version (2.00), but showed backlash against certain over-domesticated expressions in the Full System version (3.38, $p = .003$). Perceived authenticity also dropped from the w/o Transcreation version (3.65) to the Full System (2.45; $C < B$, $p = 0.008$). Objective retention did not differ between conditions ($p = .082$). This data corroborates cultural discount theory—audiences with shared Chinese character and East Asian historical backgrounds reject shallow Westernized analogies and instead prefer serious ``Explanation'' and ``Literal'' approaches. One South Korean participant stated: ``Analogizing the Terracotta Warriors to figurines is not appropriate—figurines are entertainment products, while the Warriors carry historical depth.'' This echoes the formative study finding (F8) and suggests that for culturally proximate audiences, over-adaptation can trigger rejection.

\textbf{Age effect:} We observed a notable age effect: the 25–34 age group was the only segment showing a positive shift in travel intention after viewing Condition C videos ($\Delta$ = +0.5 on a 7-point scale). In contrast, participants aged 50+ showed a decrease in travel intention after viewing any video ($\Delta$ = -0.2). This finding aligns with the formative study observation that age may be a stronger factor than culture in determining travel motivation. Younger audiences appear more responsive to experiential, immersive narratives, while older audiences may be more sensitive to perceived authenticity or decision cost.

\subsubsection{Qualitative Results: Cultural Schemas Dictate Perceived Authenticity Standards}

The open-ended comments revealed a clear gap between the two audience groups. A South Korean participant pointed to familiar cultural references and asked for less generic Chineseness: ``Romance of the Three Kingdoms is very popular in Korea, featuring Guan Yu and Tang Dynasty history more prominently would be highly appealing. Rather than globally familiar dishes like dumplings, we would prefer to see unique Chinese intangible cultural heritage and traditional craftsmanship.'' In contrast, U.S. participants cared more about narrative logic and immersion: ``The architecture is magnificent, but I want to know whether this is a day trip for an ordinary person or a week-long journey, and how I can immerse myself in the morning life of this ancient city.''

\subsection{Cross-Perspective Synthesis: Creator-Audience ``Audio-Visual Misalignment''}
\label{sec:synthesis_results}

Comparing creator behavior logs with audience comments revealed a critical perceptual misalignment.

\textbf{On the creator side:} Creators invested substantial effort in ensuring visual perfection—checking for artifacts and cinematic camera movements—operating under the assumption that visual impact is the primary factor in attracting international viewers. One creator (P14) commented: ``I thought the voice-over sounded robotic and would make the video unappealing.'' This anxiety about visual flaws persisted throughout the creation process.

\textbf{On the audience side:} Audiences demonstrated extreme sensitivity to AI-generated voice intonation and translationese, which exceeded their sensitivity to visuals. Audiences tolerated minor frame glitches or stylized rendering but felt that robotic voices, incorrect number pronunciations, or unnatural dubbing diminished the sense of authenticity. One U.S. participant noted: ``The narrator had no emotions and sounded robotic. The AI voice completely ruined what could have been a nice video.'' Another commented: ``The information was interesting, but it's difficult to feel like I'm getting realistic information about a potential travel destination from an AI-generated video.''

The misalignment between the creators' focus on visual quality and audiences' sensitivity to audio quality suggests creator attention misallocation in human-AI collaboration, where the creator may over-focus on the technical quality while under-focus on narrative authenticity and cultural depth. CultureLens could help correct this bias by redirecting creators' attention toward cultural decisions and audience empathy.

\section{Discussion}

CultureLens does what it set out to do, but the more useful question is what the results say about cross-cultural generative storytelling in general. Neither end of the pipeline can carry it alone: leaving everything to model automation fails, and so does leaving everything to the creator. What seems to work is a division of labor, with algorithmic scaffolding handling some of the load and human cultural judgment handling the rest. The rest of this section takes up three threads that emerged from the study: the shift from semantic infilling to cognitive scaffolding (Section~\ref{sec:infilling}), the limits that cultural distance places on transcreation (Section~\ref{sec:distance}), and the gap between what creators polish and what audiences actually notice (Section~\ref{sec:misalignment}).

\subsection{From Automation to Cognitive Scaffolding}
\label{sec:infilling}

Existing tools treat cross-cultural adaptation as a backend problem. The creator supplies semantic input, the system handles the rest. Our data suggest this framing is off. The difficulty lies not in generation but in what should be generated. To address this, CultureLens breaks transcreation into discrete units that a creator can see, adjust, and override.

The structural results make this concrete. When a creator switched a card's transcreation mode, the voice-over wording was not the only thing that changed. Shot duration shifted, narration density shifted, and framing shifted with them. \textit{Explanation} stretched shots and pushed the camera closer to carry historical context; \textit{Sensation} did the reverse, compressing pacing and thinning out narration. A mode, in other words, is not a label sitting on top of a script. It is a constraint that travels through the pipeline and shows up in the final audiovisual form. Prompt-based tools leave that structure implicit, which is precisely where CultureLens differs.

The NASA-TLX and SUS results line up with Sweller's account of cognitive load. Decoupling macro-level cultural strategy from micro-level rendering parameters, and giving creators explicit decision units to work with, offloads cognitive burden without taking agency away. The ablation comparison adds a caveat: structural scaffolding only helps if it comes with actionable strategic pathways. Surfacing cultural risks through entity cards, without also providing transcreation mechanisms, risks decision paralysis and frustration rather than clarity.

These findings point to a broader research direction. Multidimensional cultural parameters—high- versus low-context sensitivity indices, cultural taboo thresholds, real-time audience comprehension feedback—remain largely unexplored, and understanding how steerable transcreation generalizes to other culturally sensitive domains would require systematic work\cite{veselovsky2025localizedculturalknowledgeconserved,he2026knowledgebehaviorgapculturaltaboo,XUE2025}. Given what prior work has shown about algorithmic homogenization and ungrounded generation, such scaffolding is badly needed in international news and social journalism, cross-cultural civic and health communication, and global brand localization\cite{graham_2026_21385891,doi:10.1177/23727322251406591}.

\subsection{Cultural Distance and the Boundaries of Transcreation Strategies}
\label{sec:distance}

Our audience results (Section~\ref{sec:audience_results}) suggest that cultural distance does not simply help or hurt comprehension. It moderates in both directions. When viewers come from a low-context and culturally distant background, domestication strategies such as Analogy and Transcreation can work as cognitive bridges and soften cultural discount. When viewers are culturally closer, the same over-adaptation backfires. If the underlying historical schemas are already shared, aggressive adaptation is not read as making things easier; it is read as flattening cultural dignity and depth. This marks a theoretical boundary for generative media tools: transcreation is not automatically beneficial. Whether it works depends on how well it balances cognitive legibility against cultural fidelity, given the audience's distance from the source culture.

The generational differences we observed also point to a second issue: cultural distance is not a single, uniform variable. It interacts with demographic cohorts in dynamic ways \cite{10.3389/fpsyg.2026.1834334}. Further research could be done on modelling steerable transcreation based on audience traits, such as shared historical literacy, intergenerational media consumption habits, and semantic distance \cite{10.1145/3745238.3745452}. With these traits, generative CSTs can be further applied to other settings, such as intercultural educational gaming, multinational brand positioning, and cross-border digital heritage preservation for global diaspora communities\cite{Moullou_2025}.

\subsection{Perceptual Misalignment: What Creators Polish, What Audiences Feel}
\label{sec:misalignment}

Our cross-perspective evaluation (Section~\ref{sec:synthesis_results}) reveals a basic attention asymmetry in multimodal generative workflows. Creators tend to spend a great deal of effort removing visual artifacts, but audience trust and perceived authenticity are driven mostly by how natural the audio feels. This gap comes from different trust calibration mechanisms across modalities. While audiences might treat generated visuals as stylized illustration, voice-over narration carries the cognitive weight of empathy and epistemic authority.

This asymmetry reflects a bias prioritizing visuals across modern generative pipelines \cite{han2026physicsmultimodalpretrainingknowledge}. Future research should model multimodal credibility metrics that incorporate auditory parameters---such as acoustic prosody naturalness, dialectal nuances, and affective alignment between voice-over and visual pacing\cite{10.1093/cybsec/tyag001}. Operationalizing these audio-centric trust parameters will be vital as generative storytelling expands into high-stakes domains where voice-mediated trust and ethical transparency are paramount, including cross-cultural public health advocacy, crisis communication, and ethical synthetic journalism.

\subsection{Calibrated Trust and Entity-Level Gatekeeping}
\label{sec:gatekeeping}

Our creator findings (Section~\ref{sec:creator_results}) reveal a fundamental paradigm shift in human-AI trust calibration. In conventional HCI literature, trust calibration centers on functional capability---examining whether users over-rely on flawed system outputs or under-utilize valid algorithmic suggestions. In contrast, creator overrides in our study represent an ideological conflict of optimization criteria: creators understood the model's communicative logic yet deliberately intervened because commercialized legibility clashed with normative cultural dignity. Here, creator agency functions not merely as mechanical quality assurance, but as value-driven cultural gatekeeping that actively counters the consumable, Western-centric biases implicit in large-scale generative models.

Future research should operationalize value-sensitive governance parameters within generative workflows, such as cultural sanctity indices, sacred-versus-secular boundaries, and steerable cultural alignment weights\cite{sahoo2026memeticcapturepluralisticpolicy}. Providing granular, entity-level gatekeeping mechanisms offers a vital blueprint for scaling generative CSTs into other high-context, ethically fraught domains, including Indigenous knowledge stewardship, digital repatriation of sacred artifacts, and the decolonial archiving of endangered cultural heritage\cite{fatehkia-etal-2026-fanarguard}.

\subsection{Design Implications}

Based on these findings, we distill three design implications for cross-cultural AI creative tools.

\textbf{DI1: Provide a strategy spectrum rather than a binary switch, with entity-level control.}

Cross-cultural transcreation can be highly context-dependent, making a global ``domesticate vs. foreignize'' toggle insufficient. Systems should provide graduated controls, with expected effects and risk indicators at each level. More importantly, these controls must operate at entity-level granularity—creators should be able to apply different strategies to different cultural elements within the same video. For instance, future designers and researchers could leverage fine-tuned LLMs or prompt-based conditioning interfaces to enable per-item strategy configuration without disrupting the overall narrative flow (Section~\ref{sec:gatekeeping}).

\textbf{DI2: Use constructive friction to recalibrate creator-audience misalignment.}

To bridge the misalignment between creator and audience perceptions (Section~\ref{sec:misalignment}), systems should provide predictive feedback during the production workflow. For instance, a naturalness score for a voice-over or an estimated comprehension difficulty for a literal translation could be shown to creators before the video is finalized. Such feedback can be implemented through ML-based audio quality assessment models or LLM-powered comprehension prediction—both of which have seen rapid advances in recent years\cite{tjandra2025metaaudioboxaestheticsunified}. This ensures that creators make decisions with a fuller picture of their consequences, without restricting their ultimate agency.

\textbf{DI3: Redirect creator attention to what audiences actually care about.}

To help creators allocate effort more effectively (Section~\ref{sec:misalignment}), systems should redistribute attention weight in the interface—for instance, by embedding voice preview earlier in the workflow or adding time budget cues during visual refinement. This can be supported by voice quality assessment models that flag unnatural prosody or translationese, or by attention-tracking analytics that identify where creators spend disproportionate time relative to audience impact.

\subsection{Limitations and Future Work}

This study has several limitations. The audience sample covers only United States and South Korea. For generalization of our transcreation strategies findings, future research can focus on groups from other geographic and cultural contexts, such as Europe, Southeast Asia, and the Global South.

Visual artifacts from the underlying video generation model may have influenced audience ratings. We partially controlled for this through visual quality covariates, but fully eliminating this interference would require improvements in the models themselves. As video generation models continue to improve in consistency and fidelity, future studies will be better positioned to isolate the effect of transcreation strategies from the effect of visual generation quality.

The controlled lab setting does not capture long-term use effects. Whether creators develop pattern dependencies over repeated use, or whether they form new cognitive habits, would require longitudinal studies to assess.

Future work will pursue three directions: extending the transcreation framework to other content formats (ads, educational shorts, documentary trailers) to test its generalizability; integrating audience perception prediction models to provide real-time cultural fit feedback; and conducting longitudinal studies to observe behavioral adaptation and tool evolution over sustained use.

\section{Conclusion}

This paper presented CultureLens, an interactive video generation workbench that transforms cross-cultural video authoring from black-box prompt engineering into structured cognitive scaffolding, enabling creators to steer cultural translation through four explicit modes—Literal, Analogy, Explanation, and Sensation. Through a creator study (N=18) and an audience study (N=54), we demonstrate CultureLens' potential in reducing mental demand and stereotypical perception among Western audiences while maintaining good usability. Our findings also suggest that translation is not simply textual substitution but a restructuring of narrative framework and that cultural distance might affect translation effectiveness. We discussed design implications for cross-cultural AI creativity support tools.

\bibliographystyle{ACM-Reference-Format}
\bibliography{CHI-2027}

\appendix

\end{document}